\documentclass[aps,prd,twocolumn,superscriptaddress,nofootinbib,floatfix]{revtex4-2}

\usepackage{amsmath,amssymb}
\usepackage{bm}
\usepackage[colorlinks=true,allcolors=blue]{hyperref}

\newcommand{\pd}{\partial}
\newcommand{\eps}{\varepsilon}
\newcommand{\C}{\mathcal{C}}
\newcommand{\Lop}{\mathcal{L}}
\newcommand{\M}{\mathcal{M}}
\newcommand{\Pa}{\Pi_\alpha}
\newcommand{\Pb}{\Pi_\beta}
\newcommand{\Pp}{\Pi_\phi}

\begin{document}

\title{Consistency of reduced formulations for gravitational-wave turbulence}

\author{Marcelo Rubio}
\affiliation{Facultad de Matem\'atica, Astronom\'ia, F\'isica y Computaci\'on,
Universidad Nacional de C\'ordoba, Ciudad Universitaria, (5000) C\'ordoba, Argentina}

\author{Luis Lehner}
\affiliation{Perimeter Institute for Theoretical Physics, Waterloo, Ontario N2L 2Y5, Canada}

\begin{abstract}
The Hadad–Zakharov (HZ) formulation has been used as a reduced description of vacuum general relativity for studying gravitational-wave turbulence. We examine the HZ formulation as an initial-value problem and find that the off-diagonal equation $R_{xy}=0$ acts as a slicing condition. Moreover, it is hyperbolic in the spatial coordinates and is not propagated by the remaining evolution equations. We construct vacuum initial data satisfying the Einstein constraints for which this condition holds initially but cannot be preserved by any positive periodic lapse. Therefore, the equations used in recent simulations do not uniquely
determine the evolution and that, for nontrivial waves in periodic domains,
the Hamiltonian constraint cannot be satisfied at leading order in the
weak-field expansion about a static flat background.

\end{abstract}

\maketitle

%======================================================================
\section{Introduction}
%======================================================================

The possibility of turbulent behavior in general relativity (GR) has
attracted considerable attention, particularly in connection with the
dynamics of black holes~\cite{Carrasco12,Green14,Adams14,Yang15}.
The nonlinear character of Einstein's equations provides a natural
mechanism for energy transfer across scales. This phenomenon has been
studied from the perspective of GR using both higher-order perturbation
theory and fully nonlinear simulations; recent work identified inverse energy transfer from interactions among gravitational modes~\cite{MaEtAl2026EmergentTurbulence}. A perturbative
analysis of near-extremal Kerr black holes found an equilibrium dominated
by low multipoles, interpreted as a possible endpoint of an inverse
cascade~\cite{IulianoEtAl2025ExtremalWeather}. Transfer toward lower
frequencies has also been found for a scalar probe on a weakly perturbed
Schwarzschild background~\cite{KehagiasRiotto2026SchwarzschildTurbulence}.
Related studies of scalar-wave scattering in the Einstein--Klein--Gordon
system have demonstrated the generation of higher harmonics and spectral
broadening~\cite{CardosoEtAl2026NonlinearDynamics}. Simulations of
ultrarelativistic black-hole encounters have also revealed a broad
gravitational-wave energy spectrum with a frequency dependence reminiscent
of the Kolmogorov $\omega^{-5/3}$
scaling~\cite{ZhuPretoriusStone2026Trapping}. Examples of direct cascades
include nonlinear scalar waves near stable light
rings~\cite{RedondoYusteCardenasAvendano2025StableLightRings} and the
evolution of the ergoregion instability in rotating horizonless objects,
both in scalar models~\cite{Siemonsen2026WeaklyTurbulentSaturation} and
in fully relativistic boson-star
simulations~\cite{SiemonsenEast2026ErgoregionTurbulence}. A complementary
geometric approach examines the conditions under which gravitational
enstrophy constrains energy transfer across
scales~\cite{Lehner2026GravitationalEnstrophy}.

In Ref.~\cite{GN17}, the problem was approached from the perspective
of wave turbulence, drawing on techniques developed in fluid
dynamics~\cite{ZLF92,Nazarenko11,Galtier22}. The analysis considered
the statistical properties of an ensemble of weakly interacting
gravitational waves and adopted a reduced description of the
gravitational dynamics to investigate four-wave interactions. Within
this framework, the resulting kinetic equation admits a direct cascade
of energy and an inverse cascade of wave action. Subsequent work
revisited the derivation of the kinetic equation through a
multiple-time-scale analysis~\cite{GG24}, while numerical studies
reported evidence for both cascades within the same reduced
framework~\cite{GN21,Gay26}. An important question in assessing these
results is under what conditions solutions of the reduced system
satisfy the full Einstein equations.

These studies rely on a diagonal metric ansatz proposed in~\cite{HZ14} (HZ), involving four
functions subject to seven nontrivial Einstein equations.
The authors examined the compatibility of this
overdetermined system by considering differential
relations among the field equations~\cite{HZ14}.
Their result was subsequently interpreted as implying
that the dynamics preserves the assumed form of the
metric~\cite{GN17}. Whether this is the case warrants closer
examination from the perspective of the initial-value
problem.

In the $3+1$ formulation of GR, the Hamiltonian and momentum
constraints are imposed on the initial data, and their
propagation follows from the Bianchi identities together
with the evolution equations~\cite{ADM,Frittelli97,Reula98,
SarbachTiglio12,AbalosReula20}. The coordinate freedom is
fixed through suitable gauge conditions which, in some
cases, require solving an equation on every hypersurface,
as in maximal slicing~\cite{Estabrook73,SmarrYork78}.
When adopting a particular metric ansatz, additional care
must be exercised to ensure that the restrictions imposed
on the metric are preserved by the evolution equations.

This issue bears directly on the recent numerical
simulations reported in Ref.~\cite{Gay26}. There, the
authors consider a periodic domain and integrate the
three off-diagonal equations and the scalar wave equation,
while monitoring the remaining three. They report nonvanishing residuals
throughout the evolution, particularly in the Hamiltonian
constraint, and attribute these discrepancies to the
treatment of the Fourier modes with $k_x=0$ or $k_y=0$
in their pseudospectral implementation. The off-diagonal
equations also underlie the analytical treatments of
Refs.~\cite{GN17,GG24}.

In this work, we examine the consistency of the HZ
formulation from the perspective of the initial-value
problem. By considering the $3+1$ Einstein equations,
we show that, for vanishing shift, the off-diagonal
equation $R_{xy}=0$ plays the role of a slicing condition
required to preserve the diagonal form of the spatial
metric. Unlike the lapse equation arising in maximal
slicing, this equation is hyperbolic in the spatial
coordinates. Its solvability on periodic domains imposes
additional compatibility conditions on the data.
In fact, we construct a family of vacuum initial data
satisfying the Einstein constraints for which the lapse
equation admits positive periodic solutions, yet none
of these solutions can be continued in time while
preserving the assumed form of the metric.

We further examine the role of the Bianchi identities
in the evolution scheme adopted in Ref.~\cite{Gay26}.
To put this issue into perspective, we compare this
scheme with the constrained evolution employed by
Choptuik in his studies of critical collapse in spherical
symmetry~\cite{Choptuik93,Choptuik91}, where the Bianchi
identities, together with regularity at the origin,
guarantee that the equations not explicitly integrated
are nevertheless satisfied.

Our analysis focuses on the structure of the reduced
field equations and the conditions required for a
consistent evolution. We do not address the kinetic
description of gravitational-wave turbulence. Nevertheless,
our results impact the interpretation of the
numerical simulations of Ref.~\cite{Gay26}. In particular,
we show that the Hamiltonian constraint imposes a global
restriction on periodic initial data which is incompatible
with the perturbative ordering employed in these studies
for nontrivial gravitational waves. Consequently, a
non-vanishing Hamiltonian residual is to be expected
irrespective of numerical resolution.

The paper is organized as follows. In Sec.~\ref{sec:eqs},
we present the field equations and review the weakly
nonlinear formulation. In Sec.~\ref{sec:results}, we
analyze the lapse condition, its compatibility with the
evolution equations, and the role of the Bianchi
identities. We summarize our results in
Sec.~\ref{sec:final}. Appendix~\ref{app:polar} compares
the conditions required to preserve the metric ansatz
in the HZ and polar slicing formulations, while
Appendix~\ref{app:obstruction} provides an explicit
construction illustrating the obstruction to preserving
the diagonal ansatz. Throughout, we use geometric units
such that $G=c=1$ and metric signature $(-+++)$.

%======================================================================
\section{Field equations}\label{sec:eqs}
%======================================================================
Following Refs.~\cite{HZ14,GN17,Gay26}, we adopt
coordinates $(t,x,y,z)$ such that the line element
takes the form
\begin{equation}
ds^2 = e^{-2\phi}\left(-\gamma^2 dt^2+\beta^2dx^2+\alpha^2dy^2\right)
      + e^{2\phi}dz^2,
\label{eq:metric}
\end{equation}
where all four functions $\phi$, $\alpha$, $\beta$ and
$\gamma$ are independent of $z$, with $\alpha$, $\beta$
and $\gamma$ positive. The spacetime thus admits a
hypersurface-orthogonal spacelike Killing vector field
$\partial/\partial z$. The shift vanishes and the lapse
is given by $N=\gamma e^{-\phi}$. We adopt the convention
\[
K_{ij}=-\frac{1}{2N}\pd_th_{ij}\,,
\]
where $h_{ij}=\text{diag}\left(\beta^2\,e^{-2\phi}\,,\,\alpha^2\,e^{-2\phi}\,,\,e^{2\phi}\right)$ is the spatial metric. Their components are described through the momenta
\begin{eqnarray*}
\Pa &=& \frac{\alpha_t}{\gamma}\,,\\
\Pb &=& \frac{\beta_t}{\gamma}\,,\\
\Pp &=& \frac{\alpha\beta\,\phi_t}{\gamma}\,,
\label{eq:momenta}
\end{eqnarray*}
getting
\begin{eqnarray*}
K^x{}_x&=&-e^{\phi}\left(\frac{\Pb}{\beta}-\frac{\Pp}{\alpha\beta}\right)\,,\\
K^y{}_y&=&-e^{\phi}\left(\frac{\Pa}{\alpha}-\frac{\Pp}{\alpha\beta}\right)\,,\\
K^z{}_z&=&-e^{\phi}\,\frac{\Pp}{\alpha\beta}\,.
\end{eqnarray*}
Initial data are thus specified by the fields
$(\alpha,\beta,\phi,\Pa,\Pb,\Pp)$ on a spatial
hypersurface, subject to the Hamiltonian and momentum
constraints. For a given $\phi$, the choice of
$\gamma$ determines the lapse.

The off-diagonal components of the vacuum field equations $R_{ab}=0$ yield~\cite{HZ14,Gay26}
\begin{subequations}\label{eq:offdiag}
\begin{align}
\alpha_{tx} &= -2\alpha\,\phi_t\phi_x+\frac{\beta_t\alpha_x}{\beta}
              +\frac{\alpha_t\gamma_x}{\gamma}\,, \label{eq:Rtx}\\
\beta_{ty}  &= -2\beta\,\phi_t\phi_y+\frac{\alpha_t\beta_y}{\alpha}
              +\frac{\beta_t\gamma_y}{\gamma}\,, \label{eq:Rty}\\
\gamma_{xy} &= -2\gamma\,\phi_x\phi_y+\frac{\alpha_x\gamma_y}{\alpha}
              +\frac{\beta_y\gamma_x}{\beta}\,, \label{eq:Rxy}
\end{align}
\end{subequations}
corresponding to $R_{tx}=0$, $R_{ty}=0$, and $R_{xy}=0$, respectively. The momentum constraints along the $x$ and $y$ directions read
\begin{eqnarray} \label{eq:mom}
(\Pa)_x&=&\frac{\alpha_x}{\beta}\,\Pb-\frac{2\phi_x}{\beta}\,\Pp\,, \nonumber \\
(\Pb)_y &=& \frac{\beta_y}{\alpha}\,\Pa-\frac{2\phi_y}{\alpha}\,\Pp\, .
\end{eqnarray}
while the Hamiltonian constraint $G^t{}_t=0$ is given by
\begin{equation}
\left(\frac{\alpha_x}{\beta}\right)_{\!x}
+\left(\frac{\beta_y}{\alpha}\right)_{\!y}
=\Pa\Pb-\frac{\Pp^2}{\alpha\beta}
-\alpha\beta\left(\frac{\phi_x^2}{\beta^2}+\frac{\phi_y^2}{\alpha^2}\right)\,.
\label{eq:Ham}
\end{equation}
The left-hand side of Eq.~\eqref{eq:Ham}
is a sum of total derivatives. Consequently, on a
periodic domain, integrating this equation over a
period in both spatial directions yields
\begin{align}
 \int_{\mathbb T^2}\Pa\Pb\,dx\,dy
 &=
 \int_{\mathbb T^2}\left[
 \frac{\Pp^2}{\alpha\beta}
 +\frac{\alpha}{\beta}\phi_x^2
 +\frac{\beta}{\alpha}\phi_y^2
 \right]dx\,dy.
 \label{eq:integratedHam}
\end{align}
Since the right-hand side is nonnegative, this identity
imposes a global restriction on the admissible initial
data. In particular, nontrivial scalar field configurations
require a nonvanishing contribution from the gravitational
momenta.
The remaining components, $G^x{}_x=0$, $G^y{}_y=0$, and $R_{zz}=0$, are evolution equations for the momenta, given respectively by
\begin{subequations}\label{eq:evol}
\begin{align}
(\Pa)_t&=\left(\frac{\gamma_y}{\alpha}\right)_{\!y}
+\frac{\alpha_x\gamma_x}{\beta^2}
-\alpha\gamma\left(\frac{\Pp^2}{\alpha^2\beta^2}+\frac{\phi_x^2}{\beta^2}
-\frac{\phi_y^2}{\alpha^2}\right), \label{eq:evola}\\
(\Pb)_t&=\left(\frac{\gamma_x}{\beta}\right)_{\!x}
+\frac{\beta_y\gamma_y}{\alpha^2}
-\beta\gamma\left(\frac{\Pp^2}{\alpha^2\beta^2}-\frac{\phi_x^2}{\beta^2}
+\frac{\phi_y^2}{\alpha^2}\right), \label{eq:evolb}\\
(\Pp)_t&=\left(\frac{\alpha\gamma}{\beta}\phi_x\right)_{\!x}
+\left(\frac{\beta\gamma}{\alpha}\phi_y\right)_{\!y}\,. \label{eq:wave}
\end{align}
\end{subequations}
These equations, together with the definitions
of the momenta, provide evolution equations for
$(\alpha,\beta,\phi,\Pa,\Pb,\Pp)$ for a given choice
of $\gamma$. Neither the Hamiltonian nor
the momentum constraints involve $\gamma$, while the
evolution equations involve $\gamma$ and its spatial
derivatives, but not its time derivative.
Equation~\eqref{eq:Rxy}, on the other hand, involves
no momenta and is linear and homogeneous in $\gamma$.

\subsection{The equations in the weakly nonlinear regime}\label{sec:scheme}

The numerical simulations carried out in Ref.~\cite{Gay26}, as well as the
analytic treatments of Refs.~\cite{GN17,GG24}, are performed in the weakly
nonlinear regime, which is formulated by introducing the expansion
\begin{equation}
\phi\to\eps\phi\,;\;\;
\alpha\to1+\eps^2\tilde\alpha\,;\;\;
\beta\to1+\eps^2\tilde\beta\,;\;\;
\gamma\to1+\eps^2\tilde\gamma\,,
\label{eq:ordering}
\end{equation}
where $\eps\ll1$. At order $\eps^2$, Eqs.~(\ref{eq:offdiag}),
(\ref{eq:Ham}), (\ref{eq:evola}), and~(\ref{eq:evolb}) reduce to
\begin{subequations}\label{eq:leading}
\begin{eqnarray}
\tilde\alpha_{tx} &=& -2\phi_t\phi_x, \label{eq:leadtx}\\
\tilde\beta_{ty} &=& -2\phi_t\phi_y, \label{eq:leadty}\\
\tilde\gamma_{xy} &=& -2\phi_x\phi_y, \label{eq:leadxy}\\
\tilde\alpha_{xx}+\tilde\beta_{yy} &=& -\left(\phi_t^2+\phi_x^2+\phi_y^2\right), \label{eq:leadHam}\\
\tilde\alpha_{tt}-\tilde\gamma_{yy} &=& -\left(\phi_t^2+\phi_x^2-\phi_y^2\right), \label{eq:leadevola}\\
\tilde\beta_{tt}-\tilde\gamma_{xx} &=& -\left(\phi_t^2-\phi_x^2+\phi_y^2\right). \label{eq:leadevolb}
\end{eqnarray}
\end{subequations}
Meanwhile, $\phi$ satisfies the flat-space wave equation at leading
order, with corrections of order $\eps^2$ accounting for the
\textit{four-wave} interactions.

The reduced scheme of Ref.~\cite{Gay26} solves the three
off-diagonal equations~(\ref{eq:leadtx})--(\ref{eq:leadxy}), together
with the wave equation for $\phi$ including the $O(\eps^2)$
corrections. These correspond to Eqs.~(43a)--(43d) of
Ref.~\cite{Gay26}. The remaining three equations,
Eqs.~(\ref{eq:leadHam}), (\ref{eq:leadevola}), and~(\ref{eq:leadevolb}),
are not evolved dynamically but are instead used as diagnostics
[Eqs.~(43e)--(43g) of Ref.~\cite{Gay26}].%
\footnote{The sign of $\phi_t^2$ in Eq.~(\ref{eq:leadevolb}) differs
from that in Eq.~(43g) of Ref.~\cite{Gay26}. Ours follows from the
exact equation~(\ref{eq:evolb}), is required by the $x\leftrightarrow y$,
$\alpha\leftrightarrow\beta$ symmetry of the system, and is the one for
which $\partial_y$ of Eq.~(\ref{eq:leadevolb}) vanishes identically by
virtue of Eqs.~(\ref{eq:leadty}), (\ref{eq:leadxy}), and the wave
equation.}

It is instructive to examine how the initial data are
constructed in Ref.~\cite{Gay26}. Having specified the
initial scalar field through a narrow-band distribution
in Fourier space, with $\phi_t=0$, the authors determine
$\tilde\alpha$ and $\tilde\beta$ by imposing
[Eq.~(57) of Ref.~\cite{Gay26}]
\begin{equation}
 \tilde\alpha_{xx}=\tilde\beta_{yy}
 =-\frac12\left(\phi_x^2+\phi_y^2\right).
 \label{eq:Gay_initial}
\end{equation}
For nontrivial wave configurations, neither
of these equations admits a periodic solution.
For instance, integrating the first of these equations over
$x$ and making use of periodicity yields
\begin{equation}
 0=\left.\tilde\alpha_x\right|_0^{L_x}
 =-\frac12\int_0^{L_x}(\phi_x^2+\phi_y^2)\,dx,
\end{equation}
for every $y$, which requires $\phi$ to be spatially
constant. An analogous argument applies to the second
equation upon integration over $y$.

 While this particular splitting of
the Hamiltonian constraint introduces additional
compatibility conditions, the obstruction associated
with the spatial average is already present in
Eq.~\eqref{eq:leadHam}.
The difficulties associated with the modes $k_x=0$
and $k_y=0$ are explicitly discussed in
Ref.~\cite{Gay26}. It is worth stressing, however,
that even if the zero mode is excluded from the
initial distribution of the scalar field, it is
necessarily present in the quadratic source of the
Hamiltonian constraint. By Parseval's identity,
\begin{equation}
 \langle\phi_x^2+\phi_y^2\rangle
 =\sum_{\mathbf k}|\mathbf k|^2
 |\hat\phi_{\mathbf k}|^2,
\end{equation}
where we have adopted a Fourier normalization such
that $\langle\phi^2\rangle
=\sum_{\mathbf k}|\hat\phi_{\mathbf k}|^2$.
This contribution is independent of the phases of
the individual modes and persists irrespective of
the numerical resolution employed.

In $3+1$ language, the scheme adopted in
Ref.~\cite{Gay26} makes use of the momentum constraints
to determine $\Pa$ and $\Pb$, up to integration
functions, while the equation for $\gamma$ is solved
independently on each time slice. The evolution equations
for $\Pa$ and $\Pb$ are thus replaced by the momentum
constraints, and the corresponding diagonal equations
are monitored as consistency conditions.

As discussed in Ref.~\cite{Gay26}, the Bianchi identities
leave undetermined functions in the residuals of the
diagonal equations at leading order. The authors argue
that these functions vanish in the wave turbulence
regime. However, their numerical simulations exhibit
nonvanishing residuals throughout the evolution
[Fig.~6 of Ref.~\cite{Gay26}], with the Hamiltonian
constraint displaying a particularly pronounced
violation. In this regard, defining the Hamiltonian
constraint residual at leading order as
\begin{equation}
 \mathcal H\equiv\tilde\alpha_{xx}+\tilde\beta_{yy}
 +\phi_t^2+\phi_x^2+\phi_y^2,
\end{equation}
periodicity immediately implies
\begin{equation}
 \langle\mathcal H\rangle
 =\langle\phi_t^2+\phi_x^2+\phi_y^2\rangle.
 \label{eq:meanHam}
\end{equation}
Thus, for a given nonzero wave energy, the mean
Hamiltonian constraint residual cannot be eliminated
by increasing the numerical resolution.
%======================================================================
\section{Results}\label{sec:results}
%======================================================================

We now examine the conditions under which the diagonal
form of the metric can be preserved under evolution.
We then discuss the role of the Bianchi identities in
ensuring that the remaining Einstein equations are
satisfied in a constrained evolution scheme.

\subsection{Non-propagation of the lapse condition}\label{sec:lapse}

The assumption that the spatial metric is diagonal
imposes restrictions on both the initial data and
their evolution. In the absence of a shift,
requiring $h_{xy}=0$ throughout the evolution implies
$K_{xy}=0$ and, consequently, $\partial_t K_{xy}=0$.
To appreciate the implications of this requirement,
recall that, for a diagonal extrinsic curvature,
\begin{equation}
 {}^{(4)}R_{xy}
 ={}^{(3)}R_{xy}
 -\frac{1}{N}\left(D_xD_yN+\partial_t K_{xy}\right),
 \label{eq:Rxy_ADM}
\end{equation}
where $D_i$ and ${}^{(3)}R_{ij}$ denote, respectively,
the covariant derivative and Ricci tensor associated
with the spatial metric $h_{ij}$. Thus, in vacuum,
preserving $K_{xy}=0$ requires
\begin{equation}
 D_xD_yN=N\,{}^{(3)}R_{xy}.
 \label{eq:Kxy_ADM}
\end{equation}
A direct calculation yields
\begin{equation}
R^{(3)}_{xy}=-\phi_{xy}+\frac{\beta_y}{\beta}\phi_x
+\frac{\alpha_x}{\alpha}\phi_y-3\phi_x\phi_y \,,
\end{equation}
and since $N=\gamma\,e^{-\phi}$, we get
\begin{equation}
{}^{(4)}\!R_{xy}=-\frac{1}{\gamma}\,\Lop[\gamma],
\label{eq:Rxy_final}
\end{equation}
where the operator $\Lop$ is given by
\begin{equation}
\Lop[f]\equiv f_{xy}-\frac{\beta_y}{\beta}\,f_x-\frac{\alpha_x}{\alpha}\,f_y+2\phi_x\phi_y\,f\,.
\end{equation}
In vacuum, the
condition ${}^{(4)}\!R_{xy}=0$ implies
\begin{equation}\label{eqn2c}
\Lop[\gamma]=0\,,
\end{equation}
which constitutes a condition on the lapse. It plays a role analogous to that encountered
in maximal slicing~\cite{Estabrook73,SmarrYork78}, where
preserving the condition $K=0$ in vacuum requires
\begin{equation}
 \Delta N=NK_{ij}K^{ij}.
 \label{eq:maximal}
\end{equation}
In both cases, demanding that a component or combination
of components of the extrinsic curvature remain zero
imposes a differential equation on the lapse. There is,
however, an important difference in the character of
these equations, as we discuss below.
Let us first examine what is required to preserve
Eq.~\eqref{eqn2c}. To this end, define
\begin{equation}
\C\equiv\Lop[\gamma].
\end{equation}
The coefficients of $\Lop$ depend only on $\alpha$,
$\beta$, $\phi$ and their spatial derivatives.
Differentiating $\C$ with respect to time and using
the definitions of the momenta, we obtain
\begin{equation}
\pd_t\C=\Lop[\gamma_t]+\M ,
\label{eq:dtC}
\end{equation}
where
\begin{align}
\M={}&-\gamma_x\left(\frac{\gamma\Pb}{\beta}\right)_{\!y}
-\gamma_y\left(\frac{\gamma\Pa}{\alpha}\right)_{\!x}\nonumber\\
&+2\gamma\left[\phi_y\left(\frac{\gamma\Pp}{\alpha\beta}\right)_{\!x}
+\phi_x\left(\frac{\gamma\Pp}{\alpha\beta}\right)_{\!y}\right].
\label{eq:Msource}
\end{align}
$\M$ is completely determined by the initial
data and the choice of $\gamma$ on the hypersurface.
On the other hand, neither the constraints nor the
evolution equations~\eqref{eq:evol} determine $\gamma_t$.
Indeed, one can replace $\gamma_t$ by
$\gamma_t+\delta\gamma_t$, with $\delta\gamma_t$ an
arbitrary function on the initial hypersurface, leaving
these equations unchanged while modifying $\pd_t\C$
by $\Lop[\delta\gamma_t]$, which need not vanish.
Thus, even if the Hamiltonian and momentum constraints
and $\C=0$ are satisfied initially, the remaining
evolution equations do not guarantee $\pd_t\C=0$.
Consequently, preserving the diagonal ansatz requires
\begin{equation}
 \Lop[\gamma_t]=-\M.
 \label{eq:dtlapse}
\end{equation}

One might wonder whether the contracted Bianchi
identities provide the missing evolution equation.
However, for the diagonal metric~\eqref{eq:metric},
the only time derivatives of the Einstein tensor
appearing in the nontrivial identities
$\nabla_\mu G^\mu{}_\nu=0$ are those of $G^t{}_t$,
$G^t{}_x$ and $G^t{}_y$. In particular, no time
derivative of $G_{xy}$ enters these identities.

Let us now return to the character of the lapse
equation. Unlike maximal slicing, where the equation is elliptic, the principal part of $\Lop$ is
$\partial_x\partial_y$, with principal symbol
\begin{equation}
 P(\xi)=\xi_x\xi_y.
\end{equation}
Thus, both Eqs.~\eqref{eqn2c} and~\eqref{eq:dtlapse}
are hyperbolic in the spatial coordinates, with
characteristics $x=\mathrm{const.}$ and
$y=\mathrm{const.}$

This distinction becomes particularly relevant when
considering periodic boundary conditions. Already in the weakly nonlinear regime,
Eq.~\eqref{eq:leadxy} requires
\begin{equation}
 \int_0^{L_x}\phi_x\phi_y\,dx=0,\qquad
 \int_0^{L_y}\phi_x\phi_y\,dy=0,
\end{equation}
for all $y$ and $x$, respectively. Equivalently, the
Fourier coefficients of the source must vanish along
the lines $k_x=0$ and $k_y=0$.
Suppose now that Eq.~\eqref{eqn2c} admits a positive
periodic solution on the initial hypersurface. Does
the satisfaction of the Hamiltonian and momentum
constraints guarantee the solvability of
Eq.~\eqref{eq:dtlapse}, at least for some choice of
the initial lapse?
Interestingly, this need not be the case. In
Appendix~\ref{app:obstruction} we construct a family
of vacuum initial data satisfying the Einstein
constraints for which Eq.~\eqref{eqn2c} admits
positive periodic solutions, yet for none of these
does Eq.~\eqref{eq:dtlapse} admit a periodic solution
for $\gamma_t$. In other words, one can arrange for
\begin{equation}
 h_{xy}=K_{xy}=\partial_tK_{xy}=0
\end{equation}
on the initial hypersurface and nevertheless be unable
to further impose $\partial_t^2K_{xy}=0$. This
obstruction arises at the fully nonlinear level,
independently of the weak-field approximation.

\subsection{The role of the Bianchi identities}
\label{sec:comparison}

A related question is whether the subset of Einstein's
equations integrated in Ref.~\cite{Gay26} suffices to
guarantee that the remaining equations are satisfied.
A useful comparison is Choptuik's constrained evolution in critical collapse~\cite{Choptuik93,Choptuik91}.

In spherical symmetry, adopting polar slicing and
areal coordinates (see Appendix~\ref{app:polar}), the
Hamiltonian constraint and the slicing condition
provide radial equations for $a$ and $\alpha$,
respectively, which are integrated in~\cite{Choptuik93,Choptuik91} on each hypersurface
while the scalar field is evolved. Defining
$E^\mu{}_\nu\equiv G^\mu{}_\nu-8\pi T^\mu{}_\nu$,
and making use of $E^t{}_t=E^r{}_r=0$ and the scalar
field equation, the contracted Bianchi identities
reduce to
\begin{subequations}\label{eq:choptuik}
\begin{gather}
\pd_r\!\left(\frac{r^2\alpha^3}{a}E^t{}_r\right)=0,
\label{eq:chopa}\\
\pd_tE^t{}_r+\pd_t\ln(\alpha\,a)\,E^t{}_r
=\frac{2}{r}E^\theta{}_\theta .
\label{eq:chopb}
\end{gather}
\end{subequations}
Regularity at the origin forces $E^t{}_r$ to vanish
on every hypersurface by virtue of Eq.~\eqref{eq:chopa}.
Equation~\eqref{eq:chopb} then implies
$E^\theta{}_\theta=0$. Thus, neither the momentum
constraint nor the angular Einstein equation needs
to be imposed independently.

Let us now consider the HZ formulation. Upon imposing
$R_{tx}=R_{ty}=R_{xy}=R_{zz}=0$, the contracted
Bianchi identities reduce to
\begin{subequations}\label{eq:Bianchi_HZ}
\begin{align}
\pd_t\!\left(\alpha\beta e^{-2\phi}G^t{}_t\right)
&=\alpha\beta e^{-2\phi}\left(\frac{\beta_t}{\beta}G^x{}_x
+\frac{\alpha_t}{\alpha}G^y{}_y\right), \label{eq:BHa}\\
\pd_x\!\left(\alpha\gamma e^{-2\phi}G^x{}_x\right)
&=\alpha\gamma e^{-2\phi}\left(\frac{\gamma_x}{\gamma}G^t{}_t
+\frac{\alpha_x}{\alpha}G^y{}_y\right), \label{eq:BHb}\\
\pd_y\!\left(\beta\gamma e^{-2\phi}G^y{}_y\right)
&=\beta\gamma e^{-2\phi}\left(\frac{\gamma_y}{\gamma}G^t{}_t
+\frac{\beta_y}{\beta}G^x{}_x\right). \label{eq:BHc}
\end{align}
\end{subequations}
Of these equations, only Eq.~(\ref{eq:BHa}) involves
a time derivative of the remaining components of
Einstein's equations. Equations~(\ref{eq:BHb})
and~(\ref{eq:BHc}) involve spatial derivatives along
$x$ and $y$, respectively. Furthermore, on a periodic
domain there is no counterpart to the regularity
condition at the origin in spherical symmetry.
This can be seen explicitly in the weakly nonlinear
regime, where, to leading nontrivial order, the above
identities reduce to
\begin{equation}
 \pd_t G^t{}_t=0,\qquad
 \pd_x G^x{}_x=0,\qquad
 \pd_y G^y{}_y=0.
\end{equation}
Thus, while the Hamiltonian constraint is preserved
at this order, the remaining two equations admit
arbitrary functions $c_1(t,y)$ and $c_2(t,x)$,
respectively, as also noted in Ref.~\cite{Gay26}.
Even if these functions vanish initially, the Bianchi
identities place no restriction on their subsequent
time dependence. Consequently, the associated residuals
need not decrease with increasing numerical resolution.
The lack of uniqueness of the full nonlinear reduced
system can be illustrated by a simple example. Consider
\begin{equation}
 \phi=0,\qquad \beta=\gamma=1,\qquad
 \alpha=1+\lambda t^4,
\end{equation}
with $\lambda$ an arbitrary positive constant.
These configurations satisfy the three off-diagonal
equations, the scalar wave equation and the Hamiltonian
constraint for all times. Furthermore, at $t=0$ they
agree with Minkowski spacetime up to and including
second time derivatives of the metric. However, one
of the remaining Einstein equations requires
$\alpha_{tt}=0$, which is violated for $t\ne 0$.
Indeed, the four-dimensional Ricci scalar is
$R=2\alpha_{tt}/\alpha$. Thus, the reduced system
admits geometrically inequivalent evolutions of
the same initial data.

%======================================================================
\section{Final remarks}\label{sec:final}
%======================================================================

We have examined the consistency of the Hadad--Zakharov
formulation from the perspective of the initial-value
problem. In particular, we have shown that the
off-diagonal equation $R_{xy}=0$ constitutes a slicing
condition required to preserve the diagonal form of the
metric. As an equation for $\gamma$, it is hyperbolic
in the spatial coordinates, and its preservation does
not follow from the remaining evolution equations.
Furthermore, we have constructed vacuum initial data
satisfying the Einstein constraints for which this
condition can be satisfied initially, yet no positive
periodic lapse allows it to be preserved under
evolution.
We have also shown that integrating the three
off-diagonal equations together with the scalar wave
equation does not guarantee that the remaining
Einstein equations are satisfied, even if they hold
initially. This subset of the field equations
admits geometrically inequivalent evolutions of the
same initial data.

These results impact the interpretation of
the numerical simulations reported in
Ref.~\cite{Gay26}. In particular, certain discrepancies
attributed to the numerical implementation arise
already at the continuum level and need not decrease
with increasing resolution. While our analysis does
not address the existence of a dual cascade within
the reduced system, it raises the question of the
extent to which the observed dynamics describes
solutions of Einstein's equations.

The Hamiltonian constraint imposes a further
restriction on periodic domains. In particular,
the weakly nonlinear expansion about a static flat
background adopted in the literature is incompatible
with nontrivial gravitational waves at leading order.
Alternative perturbative expansions, in which the background evolves nontrivially at first order, would connect with the issue of linearization stability~\cite{BrillDeser73,FischerMarsden73,Moncrief75}. Whether the HZ ansatz can be retained within a consistent evolution scheme for a suitably restricted class of data remains open.
Alternatively, relaxing the diagonal restriction
may provide the additional freedom needed to
preserve the assumed symmetries while allowing
for a more general choice of gauge.

\begin{acknowledgments}
We thank Will East, Oscar Reula and S\'ebastien Galtier for useful discussions. 
We performed the calculations by hand and used Mathematica and OpenAI’s ChatGPT (Astra 6.2) to cross-check the derivations. We also used ChatGPT to help edit the manuscript. We verified all calculations ourselves and take responsibility for the results and the final text.
M.R. acknowledges financial support from SeCyT-UNC (Córdoba, Argentina).
The work of  LL is supported by the 
Natural Sciences and Engineering Research Council (NSERC) of Canada. LL is also
supported in part by the Simons Foundation through Award SFI-MPS-BH-00012593-12.
 LL also thanks financial support via the Carlo Fidani Rainer Weiss Chair at 
 Perimeter Institute and CIFAR. 
 This research was supported
in part by Perimeter Institute for Theoretical Physics.
Research at Perimeter Institute is supported in part by
the Government of Canada through the Department of
Innovation, Science and Economic Development and by
the Province of Ontario through the Ministry of Colleges
and Universities.
\end{acknowledgments}

%===================================
\appendix
\section{Preservation of the metric ansatz}\label{app:polar}

It is instructive to compare the HZ formulation with the one
employed by Choptuik in his studies of critical collapse
\cite{Choptuik93}. In both cases, the assumed form of the
metric imposes restrictions on the extrinsic curvature whose
preservation must be guaranteed by the evolution equations.
Consider first the spherically symmetric case, with a minimally
coupled massless scalar field and line element
\begin{equation}
 ds^2=-\alpha^2 dt^2+a^2 dr^2+r^2 d\Omega^2.
\end{equation}
The choice of areal radius, together with a vanishing shift,
implies $K_{\theta\theta}=0$. From the corresponding ADM
evolution equation we obtain
\begin{align}
 \partial_t K_{\theta\theta}
 &=-D_\theta D_\theta\alpha
   +\alpha\,{}^{(3)}R_{\theta\theta} \nonumber\\
 &=-\frac{\alpha r}{a^2}
 \left(\frac{\alpha_r}{\alpha}
 -\frac{a_r}{a}-\frac{a^2-1}{r}\right).
\end{align}
Requiring $\partial_t K_{\theta\theta}=0$ yields the familiar
polar slicing condition. We can now ask whether, having
satisfied this condition on a given hypersurface, we can
preserve it in time. Taking a time derivative and recalling
that $a_t=-\alpha a K$, with $K=K^r{}_r$, we get
\begin{equation}
 \partial_r\left(\frac{\alpha_t}{\alpha}\right)
 =-\partial_r(\alpha K)-\frac{2\alpha a^2K}{r}.
 \label{eq:polar_lapse_preservation}
\end{equation}
For regular data, this equation can be readily integrated to
give
\begin{equation}
 \frac{\alpha_t}{\alpha}
 =-\alpha K-2\int_0^r
 \frac{\alpha a^2K}{r'}\,dr'+f(t),
\end{equation}
where $f(t)$ accounts for the freedom in the choice of time
at the origin.

Let us now follow the same argument for the HZ metric.
In this case, $h_{xy}=0$ implies $K_{xy}=0$, and the
corresponding ADM evolution equation gives
\begin{align}
 \partial_t K_{xy}
 &=-D_xD_yN+N\,{}^{(3)}R_{xy}\nonumber\\
 &=-e^{-\phi}\left(
 \gamma_{xy}-\frac{\beta_y}{\beta}\gamma_x
 -\frac{\alpha_x}{\alpha}\gamma_y
 +2\phi_x\phi_y\gamma\right),
\end{align}
where $N=\gamma e^{-\phi}$. Thus, requiring
$\partial_t K_{xy}=0$ yields precisely Eq.~\eqref{eqn2c}.
As before, taking a time derivative of this condition and
defining $u=\gamma_t/\gamma$, we obtain
\begin{equation}
 u_{xy}
 +\left(\ln\frac{\gamma}{\beta}\right)_y u_x
 +\left(\ln\frac{\gamma}{\alpha}\right)_x u_y
 =F,
 \label{eq:hz_lapse_preservation}
\end{equation}
with
\begin{align}
 F={}&\frac{\gamma_x}{\gamma}
 \left(\frac{\gamma\Pi_\beta}{\beta}\right)_y
 +\frac{\gamma_y}{\gamma}
 \left(\frac{\gamma\Pi_\alpha}{\alpha}\right)_x
 \nonumber\\
 &-2\phi_y\left(\frac{\gamma\Pi_\phi}{\alpha\beta}\right)_x
 -2\phi_x\left(\frac{\gamma\Pi_\phi}{\alpha\beta}\right)_y.
\end{align}

In both cases the right-hand side is completely
determined by the data and the lapse on the hypersurface.
The difference lies in whether the resulting equation admits
a solution. While Eq.~\eqref{eq:polar_lapse_preservation}
can always be integrated on a regular slice,
Eq.~\eqref{eq:hz_lapse_preservation} is hyperbolic in the
spatial coordinates. On a periodic domain, its source must
belong to the range of the differential operator on the
left-hand side.

To appreciate the implications of this requirement, consider
the simple case of the equation $u_{xy}=F$. Periodicity
requires
\begin{equation}
 \int_0^{L_x} F(x,y)\,dx=0,\qquad
 \int_0^{L_y} F(x,y)\,dy=0,
\end{equation}
for all $y$ and $x$, respectively. Thus, even in this simple
case, vanishing of the spatial average of the source is
insufficient. As shown in Appendix~\ref{app:obstruction}, the
compatibility conditions arising in the nonlinear problem
need not follow from the Hamiltonian and momentum constraints,
even when the lapse equation itself admits positive periodic
solutions on the initial hypersurface.

\section{An obstruction to the preservation of the
diagonal ansatz}
\label{app:obstruction}

In this appendix we provide an example of vacuum initial
data satisfying the Hamiltonian and momentum constraints
for which the equation $R_{xy}=0$ admits positive periodic
solutions for the lapse, yet none of these solutions
can be continued in time while preserving this equation.

Consider a periodic domain with $x,y\in[0,2\pi]$ and
choose, on the initial hypersurface,
\begin{equation}
 \alpha=1,\qquad \beta=b(x,y),\qquad \phi=f(x).
\end{equation}
For convenience, we introduce
\begin{equation}
 A=\Pi_\alpha,\qquad B=\Pi_\beta,\qquad
 v=\frac{\Pi_\phi}{b}.
\end{equation}
The momentum and Hamiltonian constraints reduce to
\begin{subequations}
\label{eq:app_constraints}
\begin{align}
 A_x&=-2f'v,\\
 B_y&=b_y A,\\
 b_{yy}&=AB-bv^2-\frac{f'^2}{b},
\end{align}
\end{subequations}
respectively, while $R_{xy}=0$ gives
\begin{equation}
 \partial_y\left(\frac{\gamma_x}{b}\right)=0.
 \label{eq:app_lapse}
\end{equation}
Clearly, any positive function of $y$ alone satisfies
this last equation. More generally, we have
\begin{equation}
 \gamma_x=b(x,y)k(x),
 \label{eq:app_kernel}
\end{equation}
where periodicity requires
\begin{equation}
 \int_0^{2\pi}b(x,y)k(x)\,dx=0
 \qquad\forall\,y.
 \label{eq:app_periodicity}
\end{equation}

Let us first examine what is required to preserve
Eq.~\eqref{eq:app_lapse}. Recall that the off-diagonal
Einstein equation can be expressed as
\begin{equation}
 \partial_y\left(\frac{\gamma_x}{\beta}\right)
 -\frac{\alpha_x}{\alpha\beta}\gamma_y
 +\frac{2\gamma}{\beta}\phi_x\phi_y=0.
\end{equation}
Taking a time derivative and subsequently evaluating
the resulting expression on the initial hypersurface,
we obtain
\begin{align}
 0={}&\partial_y\left[
 \frac{(\gamma_t)_x}{b}
 -\frac{\gamma_x\gamma B}{b^2}\right]\nonumber\\
 &-\frac{\gamma_y}{b}\partial_x(\gamma A)
 +\frac{2\gamma f'}{b}\partial_y(\gamma v),
\end{align}
where we have used $\alpha_t=\gamma A$,
$\beta_t=\gamma B$ and $\phi_t=\gamma v$.
Making use of the first momentum constraint and
Eq.~\eqref{eq:app_kernel}, we get
\begin{equation}
 \partial_y\left[
 \frac{(\gamma_t)_x}{b}-k\frac{\gamma B}{b}
 \right]
 =k\gamma_y A
 -\frac{2f'}{b}\partial_y(\gamma^2v).
\end{equation}
Integrating over a period in $y$ and integrating by
parts yields
\begin{equation}
 -k\int_0^{2\pi}\gamma A_y\,dy
 =2f'\int_0^{2\pi}
 \frac{\gamma^2}{b^2}vb_y\,dy.
 \label{eq:app_compatibility}
\end{equation}
All dependence on $\gamma_t$ has disappeared.
Consequently, Eq.~\eqref{eq:app_compatibility} constitutes
a necessary condition on the initial data and the
initial lapse.

We now construct a family of initial data for which
Eqs.~\eqref{eq:app_periodicity} and
\eqref{eq:app_compatibility} cannot be simultaneously
satisfied.

\subsection{Construction of the initial data}

Let
\begin{equation}
 f(x)=-\cos x,\qquad
 \theta(x)=x-\frac12\sin(2x),
\end{equation}
and introduce $s=\sin^2x$ and $\xi=y+\theta(x)$.
Choose
\begin{equation}
 A=a+\delta\cos\xi,\qquad
 v=\delta\sin x\sin\xi,
 \label{eq:app_momenta}
\end{equation}
where $a>0$ is a constant and $\delta>0$ is sufficiently
small. Since $\theta'=2\sin^2x$, the first momentum
constraint is identically satisfied.

We seek solutions of the remaining constraints of the
form $b=b(s,\xi)$ and $B=B(s,\xi)$, both even and
periodic in $\xi$. Introducing
\begin{equation}
 b=1+su,\qquad B=sw,
\end{equation}
the remaining equations are satisfied provided
\begin{subequations}
\label{eq:app_rescaled}
\begin{align}
 w_\xi&=(a+\delta\cos\xi)u_\xi,\\
 u_{\xi\xi}&=(a+\delta\cos\xi)w
 -\delta^2(1+su)\sin^2\xi
 -\frac{1}{1+su}.
\end{align}
\end{subequations}
We further require $\langle u\rangle_\xi=0$, where
brackets denote the average over a period in $\xi$.
This system is regular also at $s=0$.

For $\delta=0$, a solution is given by
$u=0$ and $w=1/a$. To establish the existence of nearby
solutions, consider the linearization of
Eqs.~\eqref{eq:app_rescaled} about this solution,
\begin{align}
 W_\xi-aU_\xi&=p,\\
 U_{\xi\xi}-aW-sU&=q,
\end{align}
where $p$ and $q$ are arbitrary odd and even periodic
functions, respectively. Letting $P$ denote the
zero-mean periodic primitive of $p$, we obtain
\begin{align}
 W&=aU+P-\frac{\langle q\rangle_\xi}{a},\\
 U_{\xi\xi}-(a^2+s)U
 &=q-\langle q\rangle_\xi+aP.
\end{align}
The last equation admits a unique even periodic solution
of vanishing mean, with inverse uniformly bounded for
$s\in[0,1]$.

More precisely, the linearized operator is an isomorphism
between
$C^{2,\eta}_{\rm even,0}\times C^{1,\eta}_{\rm even}$
and
$C^{0,\eta}_{\rm odd}\times C^{0,\eta}_{\rm even}$,
with $0<\eta<1$, where the subscript $0$ denotes
vanishing mean. The implicit function theorem and
compactness of $[0,1]$ then guarantee the existence
of smooth solutions for sufficiently small $|\delta|$,
depending smoothly on $s$ and $\delta$, with $b>0$.

An important property of these solutions follows by
differentiating the second of
Eqs.~\eqref{eq:app_rescaled} with respect to $\xi$
and making use of the first. Defining $r=u_\xi$, we
obtain
\begin{align}
 -r_{\xi\xi}
 &+\left[(a+\delta\cos\xi)^2
 -\delta^2s\sin^2\xi+\frac{s}{b^2}\right]r
 \nonumber\\
 &=\delta\sin\xi\left(w+2\delta b\cos\xi\right).
\end{align}
Since $u$ is even and periodic, $r(0)=r(\pi)=0$.
For sufficiently small positive $\delta$, the coefficient
multiplying $r$ on the left-hand side is strictly positive,
as is the right-hand side for $0<\xi<\pi$. The maximum
principle then implies that $r>0$ in this interval.
By odd reflection and recalling that $b_\xi=sr$, we
conclude that
\begin{equation}
 b_\xi\sin\xi>0,\qquad
 s>0,\quad \sin\xi\neq0.
 \label{eq:app_sign}
\end{equation}

\subsection{Incompatibility with periodicity}

For the data constructed above,
Eq.~\eqref{eq:app_compatibility} becomes
\begin{equation}
 k(x)\int_0^{2\pi}\gamma\sin\xi\,dy
 =2\sin^2x\int_0^{2\pi}
 \frac{\gamma^2}{b^2}b_\xi\sin\xi\,dy.
 \label{eq:app_sign_k}
\end{equation}
By Eq.~\eqref{eq:app_sign}, the right-hand side is
strictly positive whenever $\sin x\neq0$. Thus $k$
cannot vanish in either of the intervals $(0,\pi)$
and $(\pi,2\pi)$ and must have a definite sign in each.

On the other hand, averaging
Eq.~\eqref{eq:app_periodicity} over $y$ and recalling
that $\langle b\rangle_\xi=1$, we get
\begin{equation}
 \int_0^{2\pi}k(x)\,dx=0.
\end{equation}
Consequently, $k$ must have opposite signs in these
two intervals.

Consider now the first sine moment of
Eq.~\eqref{eq:app_periodicity}. Since $b$ is even
in $\xi$, we have
\begin{align}
 \int_0^{2\pi}b(x,y)\sin y\,dy
 &=-\sin\theta(x)
 \int_0^{2\pi}b(s,\xi)\cos\xi\,d\xi
 \nonumber\\
 &=\sin\theta(x)
 \int_0^{2\pi}b_\xi(s,\xi)\sin\xi\,d\xi.
\end{align}
The last integral is strictly positive for $s>0$.
Thus, periodicity requires
\begin{equation}
 \int_0^{2\pi}
 k(x)\sin\theta(x)Q(\sin^2x)\,dx=0,
\end{equation}
where
\begin{equation}
 Q(s)=\int_0^{2\pi}b_\xi(s,\xi)\sin\xi\,d\xi.
\end{equation}

However, $\theta(x)$ increases monotonically from
$0$ to $\pi$ in the first interval and from $\pi$ to
$2\pi$ in the second. Hence, $\sin\theta(x)$ changes
sign precisely where $k(x)$ does. The integrand
therefore has the same strict sign in both intervals,
in contradiction with the above requirement.

We conclude that no positive periodic lapse satisfying
$R_{xy}=0$ admits a periodic time derivative compatible
with $\partial_tR_{xy}=0$ for the data constructed here.
The obstruction concerns the preservation of the assumed
coordinate conditions and has no effect on the existence
of a vacuum development of the initial data themselves. The obstruction is global in nature; i.e., it arises from the periodicity
conditions \eqref{eq:app_periodicity} and \eqref{eq:app_compatibility}, and has no local counterpart. 
We stress that, although a small parameter was employed
in constructing the data, the argument uses the full
nonlinear Einstein equations.

%===================================
\bibliography{biblio}

@article{MaEtAl2026EmergentTurbulence,
  author        = {Ma, Sizheng and Lehner, Luis and Yang, Huan and
                   Kidder, Lawrence E. and Pfeiffer, Harald P. and
                   Scheel, Mark A.},
  title         = {Emergent Turbulence in Nonlinear Gravity},
  journal       = {Phys. Rev. Lett.},
  volume        = {136},
  pages         = {061401},
  year          = {2026},
  doi           = {10.1103/c9m4-mj3t},
  eprint        = {2508.13294},
  archivePrefix = {arXiv}
}

@misc{Lehner2026GravitationalEnstrophy,
  author        = {Lehner, Luis},
  title         = {Gravitational Enstrophy: Local Geometric Origin
                   and Energy-Cascade Constraints},
  year          = {2026},
  eprint        = {2608.03697},
  archivePrefix = {arXiv},
  primaryClass  = {gr-qc},
  url           = {https://arxiv.org/abs/2608.03697}
}

@article{RedondoYusteCardenasAvendano2025StableLightRings,
  author        = {Redondo-Yuste, Jaime and
                   C{\'a}rdenas-Avenda{\~n}o, Alejandro},
  title         = {Perturbative and nonlinear analyses of gravitational
                   turbulence in spacetimes with stable light rings},
  journal       = {Phys. Rev. D},
  volume        = {111},
  pages         = {124009},
  year          = {2025},
  doi           = {10.1103/hy3r-ww3w},
  eprint        = {2502.18643},
  archivePrefix = {arXiv}
}

@article{Siemonsen2026WeaklyTurbulentSaturation,
  author        = {Siemonsen, Nils},
  title         = {Weakly Turbulent Saturation of the Nonlinear
                   Scalar Ergoregion Instability},
  journal       = {Phys. Rev. Lett.},
  volume        = {136},
  pages         = {171401},
  year          = {2026},
  doi           = {10.1103/ytqg-v1j8},
  eprint        = {2510.07467},
  archivePrefix = {arXiv}
}

@article{SiemonsenEast2026ErgoregionTurbulence,
  author        = {Siemonsen, Nils and East, William E.},
  title         = {Nonlinear evolution of the ergoregion instability:
                   Turbulence, bursts of radiation, and black hole formation},
  journal       = {Phys. Rev. D},
  volume        = {114},
  pages         = {064022},
  year          = {2026},
  doi           = {10.1103/2jnw-68dm},
  eprint        = {2512.10526},
  archivePrefix = {arXiv}
}

@article{KehagiasRiotto2026SchwarzschildTurbulence,
  author        = {Kehagias, Alex and Riotto, Antonio},
  title         = {{Schwarzschild} black hole turbulence: scalar probe},
  journal       = {JCAP},
  year          = {2026},
  volume        = {08},
  pages         = {052},
  doi           = {10.1088/1475-7516/2026/08/052},
  eprint        = {2512.05003},
  archivePrefix = {arXiv}
}

@article{IulianoEtAl2025ExtremalWeather,
  author        = {Iuliano, Claudio and Hollands, Stefan and
                   Green, Stephen R. and Zimmerman, Peter},
  title         = {Extremal black hole weather},
  journal       = {Phys. Rev. D},
  volume        = {111},
  pages         = {124038},
  year          = {2025},
  doi           = {10.1103/PhysRevD.111.124038},
  eprint        = {2412.02821},
  archivePrefix = {arXiv},
  primaryClass  = {gr-qc}
}

@book{ZLF92,
  author    = {Zakharov, Vladimir E. and L'vov, Victor S. and Falkovich, Gregory},
  title     = {Kolmogorov Spectra of Turbulence {I}: Wave Turbulence},
  series    = {Springer Series in Nonlinear Dynamics},
  publisher = {Springer},
  address   = {Berlin},
  year      = {1992},
  doi       = {10.1007/978-3-642-50052-7}
}

@article{Yang15,
  author = {Yang, Huan and Zimmerman, Aaron and Lehner, Luis},
  title = {Turbulent Black Holes},
  journal = {Phys. Rev. Lett.},
  volume = {114},
  pages = {081101},
  year = {2015},
  doi = {10.1103/PhysRevLett.114.081101},
  eprint = {1402.4859},
  archivePrefix = {arXiv},
  primaryClass = {gr-qc}
}

@article{Adams14,
  author        = {Adams, Allan and Chesler, Paul M. and Liu, Hong},
  title         = {Holographic Turbulence},
  journal       = {Phys. Rev. Lett.},
  volume        = {112},
  pages         = {151602},
  year          = {2014},
  doi           = {10.1103/PhysRevLett.112.151602},
  eprint        = {1307.7267},
  archivePrefix = {arXiv},
  primaryClass  = {hep-th}
}

@book{Nazarenko11,
  author    = {Nazarenko, Sergey},
  title     = {Wave Turbulence},
  series    = {Lecture Notes in Physics},
  volume    = {825},
  publisher = {Springer},
  address   = {Berlin},
  year      = {2011},
  doi       = {10.1007/978-3-642-15942-8}
}

@misc{ZhuPretoriusStone2026Trapping,
  author        = {Zhu, Hengrui and Pretorius, Frans and Stone, James M.},
  title         = {Trapping, Irregular Waveforms, and Efficient Radiation
                   in Ultra-relativistic Black Hole Encounters},
  year          = {2026},
  eprint        = {2604.26253},
  archivePrefix = {arXiv},
  primaryClass  = {gr-qc}
}

@misc{CardosoEtAl2026NonlinearDynamics,
  author        = {Cardoso, Vitor and Redondo-Yuste, Jaime and
                   Sperhake, Ulrich and Tuncer, Furkan},
  title         = {Nonlinear Dynamics in General Relativity},
  year          = {2026},
  eprint        = {2603.04501},
  archivePrefix = {arXiv},
  primaryClass  = {gr-qc}
}

@book{Galtier22,
  author    = {Galtier, S{\'e}bastien},
  title     = {Physics of Wave Turbulence},
  publisher = {Cambridge University Press},
  address   = {Cambridge, England},
  year      = {2023},
  doi       = {10.1017/9781009275880}
}

@article{GN17,
  author  = {Galtier, S{\'e}bastien and Nazarenko, Sergey V.},
  title   = {Turbulence of Weak Gravitational Waves in the Early Universe},
  journal = {Phys. Rev. Lett.},
  volume  = {119},
  pages   = {221101},
  year    = {2017},
  doi     = {10.1103/PhysRevLett.119.221101}
}

@article{GG24,
  author  = {Gay, Beno{\^\i}t and Galtier, S{\'e}bastien},
  title   = {Gravitational wave turbulence: {A} multiple time scale approach for quartic wave interactions},
  journal = {Phys. Rev. D},
  volume  = {109},
  pages   = {083531},
  year    = {2024},
  doi     = {10.1103/PhysRevD.109.083531}
}

@article{GN21,
  author  = {Galtier, S{\'e}bastien and Nazarenko, Sergey V.},
  title   = {Direct Evidence of a Dual Cascade in Gravitational Wave Turbulence},
  journal = {Phys. Rev. Lett.},
  volume  = {127},
  pages   = {131101},
  year    = {2021},
  doi     = {10.1103/PhysRevLett.127.131101}
}

@article{Gay26,
  author  = {Gay, Beno{\^\i}t and Babichev, Eugeny and Galtier, S{\'e}bastien and Noui, Karim},
  title   = {Toward gravitational wave turbulence within the {Hadad-Zakharov} metric},
  journal = {Phys. Rev. D},
  volume  = {113},
  pages   = {124074},
  year    = {2026},
  doi     = {10.1103/vc5p-c3w8}
}

@article{Carrasco12,
  author  = {Carrasco, Federico and Lehner, Luis and Myers, Robert C. and Reula, Oscar and Singh, Ajay},
  title   = {Turbulent flows for relativistic conformal fluids in $2+1$ dimensions},
  journal = {Phys. Rev. D},
  volume  = {86},
  pages   = {126006},
  year    = {2012},
  doi     = {10.1103/PhysRevD.86.126006}
}

@article{Green14,
  author  = {Green, Stephen R. and Carrasco, Federico and Lehner, Luis},
  title   = {Holographic Path to the Turbulent Side of Gravity},
  journal = {Phys. Rev. X},
  volume  = {4},
  pages   = {011001},
  year    = {2014},
  doi     = {10.1103/PhysRevX.4.011001}
}

@article{HZ14,
  author  = {Hadad, Y. and Zakharov, V.},
  title   = {Transparency of strong gravitational waves},
  journal = {J. Geom. Phys.},
  volume  = {80},
  pages   = {37--48},
  year    = {2014},
  doi     = {10.1016/j.geomphys.2014.02.004}
}

@article{ADM,
  author  = {Arnowitt, Richard and Deser, Stanley and Misner, Charles W.},
  title   = {Republication of: {The} dynamics of general relativity},
  journal = {Gen. Relativ. Gravit.},
  volume  = {40},
  pages   = {1997--2027},
  year    = {2008},
  doi     = {10.1007/s10714-008-0661-1}
}

@article{Frittelli97,
  author  = {Frittelli, Simonetta},
  title   = {Note on the propagation of the constraints in standard $3+1$ general relativity},
  journal = {Phys. Rev. D},
  volume  = {55},
  pages   = {5992--5996},
  year    = {1997},
  doi     = {10.1103/PhysRevD.55.5992}
}

@article{Reula98,
  author  = {Reula, Oscar A.},
  title   = {Hyperbolic Methods for {Einstein's} Equations},
  journal = {Living Rev. Relativity},
  volume  = {1},
  pages   = {3},
  year    = {1998},
  doi     = {10.12942/lrr-1998-3}
}

@article{SarbachTiglio12,
  author  = {Sarbach, Olivier and Tiglio, Manuel},
  title   = {Continuum and Discrete Initial-Boundary Value Problems and {Einstein's} Field Equations},
  journal = {Living Rev. Relativity},
  volume  = {15},
  pages   = {9},
  year    = {2012},
  doi     = {10.12942/lrr-2012-9}
}

@article{AbalosReula20,
  author  = {Abalos, Fernando and Reula, Oscar},
  title   = {On necessary and sufficient conditions for strong hyperbolicity in systems with constraints},
  journal = {Classical Quantum Gravity},
  volume  = {37},
  pages   = {185012},
  year    = {2020},
  doi     = {10.1088/1361-6382/ab954c}
}

@article{Estabrook73,
  author  = {Estabrook, Frank B. and Wahlquist, Hugo D. and Christensen, Steven and DeWitt, Bryce and Smarr, Larry and Tsiang, Elaine},
  title   = {Maximally Slicing a Black Hole},
  journal = {Phys. Rev. D},
  volume  = {7},
  pages   = {2814--2817},
  year    = {1973},
  doi     = {10.1103/PhysRevD.7.2814}
}

@article{SmarrYork78,
  author  = {Smarr, Larry and York, Jr., James W.},
  title   = {Kinematical conditions in the construction of spacetime},
  journal = {Phys. Rev. D},
  volume  = {17},
  pages   = {2529--2551},
  year    = {1978},
  doi     = {10.1103/PhysRevD.17.2529}
}

@article{Choptuik93,
  author  = {Choptuik, Matthew W.},
  title   = {Universality and scaling in gravitational collapse of a massless scalar field},
  journal = {Phys. Rev. Lett.},
  volume  = {70},
  pages   = {9--12},
  year    = {1993},
  doi     = {10.1103/PhysRevLett.70.9}
}

@article{Choptuik91,
  author  = {Choptuik, Matthew W.},
  title   = {Consistency of finite-difference solutions of {Einstein's} equations},
  journal = {Phys. Rev. D},
  volume  = {44},
  pages   = {3124--3135},
  year    = {1991},
  doi     = {10.1103/PhysRevD.44.3124}
}

@article{BrillDeser73,
  author  = {Brill, Dieter R. and Deser, Stanley},
  title   = {Instability of closed spaces in general relativity},
  journal = {Commun. Math. Phys.},
  volume  = {32},
  pages   = {291--304},
  year    = {1973},
  doi     = {10.1007/BF01645610}
}

@article{FischerMarsden73,
  author  = {Fischer, Arthur E. and Marsden, Jerrold E.},
  title   = {Linearization stability of the {Einstein} equations},
  journal = {Bull. Am. Math. Soc.},
  volume  = {79},
  pages   = {997--1003},
  year    = {1973},
  doi     = {10.1090/S0002-9904-1973-13299-9}
}

@article{Moncrief75,
  author  = {Moncrief, Vincent},
  title   = {Spacetime symmetries and linearization stability of the {Einstein} equations. {I}},
  journal = {J. Math. Phys.},
  volume  = {16},
  pages   = {493--498},
  year    = {1975},
  doi     = {10.1063/1.522572}
}
\end{document}